\documentclass[twocolumn]{svjour3}           
\smartqed  
\journalname{Human-Oriented AI for Public Value}

\usepackage{natbib}
\usepackage{graphicx}
\usepackage{multirow}
\usepackage[export]{adjustbox}
\usepackage{lipsum}
\usepackage{mathabx}
\usepackage{booktabs}

\usepackage{changepage}
\usepackage{dblfloatfix}
\usepackage{url}

\usepackage{float}
\usepackage{tikz}
\usetikzlibrary{positioning,calc}
\usetikzlibrary{positioning, shapes, arrows.meta}

\usepackage{xcolor}
\definecolor{layerblue}{RGB}{200,218,242}

\usepackage{enumitem}
\usepackage{tabularx}

\begin{document}

\title{\textbf{Human-Oriented AI for Public Value: A Socio-Technical Framework for Designing and Governing AI Systems}}

\subtitle{}
\titlerunning{Human-Oriented AI for Public Value} 
\author{Viviana Bastidas \and Jennifer Schooling}

\authorrunning{Bastidas and Schooling} 

\institute{V. Bastidas   \at Department of Engineering, University of Cambridge, Cambridge, UK\\
            \email{vab44@cam.ac.uk}  \and
            J. Schooling \at Faculty of Science and Engineering, Anglia Ruskin University, Cambridge, UK\\
            \email{jennifer.schooling@aru.ac.uk} 
 }

\date{}
\maketitle

\begin{abstract}

Artificial intelligence (AI) is transforming the way information systems are conceptualised, designed and deployed in public-sector organisations. Yet, how these organisations govern and manage AI-based systems in socio-technical practice is an open challenge. This paper examines how socio-technical design can align technical architectures of those systems with organisational governance, ethical principles, and public value. We develop the \textit{Human-Oriented AI} framework as a socio-technical approach that integrates technical architectures, institutional governance, ethical responsibility, and public value creation to orient AI-based system design and deployment toward human, organisational, and societal needs. This paper illustrates the use of \textit{Human-Oriented AI}, drawing on the analysis of a real-world case study of a Large Language Model-based tool in urban planning. The findings suggest that even when technical and ethical safeguards are present, public value creation and professional trust remain fragile without formalised accountability policies, coordination between sponsors and planners, and workflow integration. The socio-technical framework offers a structured approach for practitioners to assess alignment across layers, identify governance gaps, and trace how design decisions support or undermine intended public value outcomes. This work informs both Information Systems debates and public-sector practice, supporting responsible socio-technical design and governance to ensure that AI-based systems serve the needs of people, organisations, and the wider society.


\end{abstract}
\section{Introduction}
\label{sec:introduction}

Artificial intelligence (AI) has challenged the existing understanding of organisations, governance, and management~\citep{ramaul2025rethinking}. It has rapidly emerged as a key topic within the research agendas of Information Systems (IS) and public management~\citep{sarker2019sociotechnical,smith2026demonstrate}. In practice, the ambition to deploy AI-based systems~\citep{buxmann2021ai} that create public value, align with the strategic goals, and adhere to ethical principles requires a holistic view of organisations as socio-technical systems~\citep{Bastidas2024,panagiotopoulos2019public}. However, AI projects can often struggle to scale or fail because they are predominantly focused on one aspect of the system, commonly technology, and neglect to design the complex interdependencies that exist between people, policies, regulations, strategies, and processes. This has resulted in AI-based systems that pose significant risks and challenges, such as citizen surveillance, privacy threats, misinformation and loss of public trust~\citep{AIAAIC2019,OECD2024}. A variety of AI guidelines and ethical principles have been introduced to address concerns related to bias, transparency, accountability, fairness, privacy, and the ethical use of AI technologies across the public and private sectors~\citep{mittelstadt2019principles}. However, the governance (planning, management, operation, and use) of AI-based systems needs to move beyond high-level ethics principles and guidelines and progress toward a more socio-technical design and governance process~\citep{Dignum2017ResponsibleAI,figueras2022exploring}. 

The governance and design of AI-based systems are inherently socio-technical challenges~\citep{ibitoye2025rethinking}. These systems are not neutral artefacts. They are embedded in organisational processes, and constrained by existing capacities, structures, cultures, stakeholder expectations and (often) conflicting goals. IS research has long examined the design of socio-technical systems and its organisational implications~\citep{mumford2006story,sarker2019sociotechnical}. Yet, the emergence of novel AI technologies (e.g. Deep Learning and Generative AI) intensifies the need for comprehensive approaches that bridge technical architectures, organisational cultures and objectives, and ethical governance for public value creation~\citep{sharma2026generative}. 

Human-Centred AI (HCAI) has emerged as a potential approach to design and develop AI-based systems in a way that prioritises human values, needs, and well-being~\citep{schmager2025understanding}. The HCAI framework proposed by~\citet{shneiderman2020human} argues that well-designed automation preserves human control where appropriate, improving performance and fostering creativity. It also recognises that some contexts require greater human or computer control and highlights the risks of excessive reliance on either. The development of HCAI systems involves embedding human values and system requirements through human-centred design practices~\citep{schmager2025understanding}. A governance perspective on HCAI also highlights the need for governance structures spanning software engineering practices, organisational safety culture, and independent oversight~\citep{shneiderman2020three}. In the public sector,~\citet{sigfrids2023human} further argue for a systemic approach that expands traditional user-centred design to include the perspectives of communities and the wider society. However, existing approaches lack a unified operational structure that connects technical architectures, institutional governance, ethical deliberation, and public value to guide the design of AI-based systems~\citep{fatima2022public,figueras2022exploring,afroogh2024embedded}. 

This paper addresses this gap through the following research question: \textit{How can public-sector organisations structure the socio-technical design of AI-based systems to align technical architectures with institutional governance, ethical responsibility, and public value?} We define \textit{Human-Oriented AI} as a socio-technical approach to the design and governance of AI-based systems that integrates technical architectures, institutional governance, ethical responsibility, and public value creation to orient system development and deployment toward human, organisational, and societal needs. We build on earlier research on socio-technical AI-based system design that proposed four socio-technical layers centred on public value creation~\citep{Bastidas2024}. This paper develops that research direction into the \textit{Human-Oriented AI} framework by specifying its core components and articulating the relationships between the layers. It develops Planning and Review questions to help practitioners structure the design and evaluation of AI-based systems. The framework can support planning before deployment and review of existing or piloted systems. The framework comprises four interdependent layers: Governance and Management; Public Value Creation; Ethics and Responsible Innovation; and Data, Digital, and Infrastructure. These layers operate within a broader organisational and societal context. 

This paper illustrates the review use of the framework through a qualitative case study of a Large Language Model (LLM)-based tool developed for an English local authority planning service. The findings suggest that even when technical and ethical safeguards are present, public value creation and professional trust remain fragile without formalised accountability policies, sponsor-planner coordination, and workflow integration. \textit{Human-Oriented AI} provides practitioners with a structured framework to assess alignment across layers, identify governance gaps, and trace how design decisions support or undermine intended public value outcomes. This paper contributes to IS research on socio-technical design and governance by developing a conceptual framework that connects AI-based system design decisions, governance mechanisms, and public value outcomes. In doing so, it brings HCAI into dialogue with a socio-technical perspective that foregrounds human needs and public value in public-sector organisations. 

The remainder of the paper is organised as follows: Section~\ref{sec:context} develops the theoretical background and problem motivation. Section~\ref{sec:methodology} presents the methodology followed by this study. Section~\ref{sec:HumanOrientedAIFramework} presents the \textit{Human-Oriented AI} framework, and Section~\ref{sec:caseStudy} illustrates its analytical application through the case study. Section~\ref{sec:discussion} discusses the findings and leads to Section~\ref{sec:contribution}, where the research contributions and implications of this study are summarised. Finally, Section~\ref{sec:conclusion} concludes the paper, including limitations and directions for future research.

\section{Theoretical Background and Problem Motivation}
\label{sec:context}

This section develops the theoretical background and problem motivation for \textit{Human-Oriented AI}. It first examines the adoption of AI-based systems in the public sector and the role of public value. It then reviews socio-technical systems and Human-Centred AI (HCAI) to position the design and governance challenge at the organisational level. Finally, it examines existing responsible AI frameworks and published evidence from UK local-authority workshops to identify the integration gap motivating this study.

\subsection{Public-Sector AI and Public Value}

Many public-sector organisations and their digital service providers are increasingly adopting AI-based systems to support policymaking, citizen engagement, administrative processes, and public-service delivery~\citep{androutsopoulou2019transforming,papadakis2024explainable,bright2025generative}. These systems include a range of technologies, from decision-support and classification systems to the rapidly growing use of generative AI. Public-sector professionals already use generative AI to support common administrative tasks, such as drafting responses to emails and summarising text~\citep{bright2025generative}. This wider adoption creates opportunities to improve organisational capability and service delivery, but it also introduces technical, organisational, and societal risks.

Generative AI technologies, for instance, are non-deterministic and prone to hallucination, which challenges their adoption in tasks requiring robust and reliable responses~\citep{cabrera2025systems}. The Artificial Intelligence Playbook for the UK Government also identifies limitations associated with sensitive contexts, the replication of bias, and the lack of domain expertise~\citep{aiplaybook2025}. These limitations are particularly important when AI-based systems involve data about vulnerable populations, public-service provision, or interactions with citizens, where unreliable outputs may affect people and public trust. Although these risks are particularly visible in generative AI, they illustrate a wider need to consider how technical choices interact with organisational processes, governance responsibilities, and the social contexts in which AI-based systems are deployed. Addressing these interdependencies from the early stages of design is critical to the responsible deployment of AI-based systems~\citep{Dignum2017ResponsibleAI,figueras2022exploring,Bastidas2024}.

Public value provides a foundation for examining what these systems are intended to achieve in the public sector. Public value concerns the improvement of service performance, the outcomes valued by citizens and society, the legitimacy and support required to pursue those outcomes, and the operational capacity needed to deliver them~\citep{moore1997creating,o2007new,Bryson2014}. Digital technologies can create public value through their interaction with organisational capabilities, institutional arrangements, and the wider public-service environment~\citep{panagiotopoulos2019public}. Trustworthy use depends on the technical performance of an AI-based system, but it also requires legitimacy, accountability, and confidence in how the system is governed and used~\citep{smith2026demonstrate}.

This distinction is important because the person operating an AI-based system is not necessarily the person most affected by its outputs. A system may support the work of a public servant while influencing decisions, services, or processes that affect citizens and communities. Consequently, technical efficiency alone does not demonstrate public value. The design of AI-based systems must connect technical architectures with organisational capabilities, governance arrangements, ethical responsibility, and the needs of affected stakeholders. This creates a socio-technical design challenge that requires attention to the interdependencies between the technical system and the organisational and societal context in which it operates.

\subsection{Socio-Technical Systems and Human-Centred AI}

Socio-technical systems theory provides a foundation for examining the interdependencies between technology, people, organisations, and their wider environment. It views organisational outcomes as emerging from interactions between both social and technical arrangements~\citep{bostrom1977mis,mumford2006story,sarker2019sociotechnical}. The central principle of joint optimisation stresses that technical systems and organisational arrangements should be designed together so that changes in one are considered in relation to their effects on the other~\citep{clegg2000sociotechnical,pasmore2019reflections}.

In AI-based systems, technical arrangements include data, models, digital infrastructure, interfaces, and performance measures. Social and organisational arrangements include professional roles, decision authority, working practices, organisational capabilities, policies, and relationships with affected stakeholders. These arrangements are interdependent. Technical design decisions may redistribute decision-making authority, alter professional judgement, or introduce new accountability requirements. Conversely, organisational policies, capabilities, and working practices influence how an AI-based system is developed, interpreted, and used. A technically reliable system may therefore fail to create public value when it is not supported by appropriate governance, organisational capacity, or integration with existing work practices.

The public-sector context adds a further consideration. AI-based systems operate within institutional and societal environments in which organisations must account for citizens, communities, democratic legitimacy, and public value. Their design cannot be assessed only through technical performance or the experience of the direct system user. It must also consider people who may never interact with the technology but remain affected by its outputs and organisational consequences.

Human-Centred AI (HCAI) complements this socio-technical perspective by prioritising human values, needs, and well-being in AI design~\citep{schmager2025understanding}. \citet{shneiderman2020human} argues that well-designed automation can preserve human control where appropriate, improving performance and fostering creativity. HCAI also recognises that some contexts require greater human or computer control and highlights the risks of excessive reliance on either. Its governance perspective extends attention beyond system interaction to software engineering practices, organisational safety culture, and independent oversight~\citep{shneiderman2020three}. In the public sector, a systemic approach to human-centricity in AI governance includes communities, wider society, affected stakeholders, and the broader socio-technical environment~\citep{sigfrids2023human}. However, limited guidance remains on how these human-centred and governance concerns can be operationalised to align technical architectures, institutional governance, ethical responsibility, and public value in the design of AI-based systems within public-sector organisations.

\subsection{Gaps in Existing Responsible AI Frameworks and Local-Government Practice}

Existing research offers complementary approaches for supporting the responsible design and governance of AI-based systems. The public AI canvas supports high-level project planning by connecting AI initiatives with public value in government organisations~\citep{fatima2022public}. The hourglass model connects environmental pressures, organisational governance, and practices across the AI system lifecycle~\citep{mantymaki2022putting}.~\citet{leslie2019understanding} provides a guide for ethical and safe public-sector AI project delivery. It combines ethical values, actionable principles, and governance processes. Ethical assurance uses structured arguments to assess whether data-driven technologies meet ethical goals~\citep{burr2023ethical}. Embedded ethics integrates ethical considerations into domain practices~\citep{afroogh2024embedded}. Risk management approaches incorporate ethical AI risks into organisational risk processes in the public sector~\citep{sattlegger2024beyond}. Technical architecture approaches provide guidance on data, models, software components, and system implementation~\citep{papageorgiou2024enhancing}. Together, these approaches offer complementary guidance on planning, governance, ethical reasoning, risk management, and technical implementation. However, their differing emphases create a practical integration challenge for city professionals and managers when connecting public value and ethical commitments with organisational governance and technical decisions across the lifecycle of AI-based systems.

Recent IS research has advanced a design perspective on AI-based systems.~\citet{abbasi2024pathways} articulate pathways for design research on AI,~\citet{herath2025design} develop design principles to support decision-making with AI, and~\citet{rai2026fair} propose a design theory for AI fairness.~\citet{smith2026demonstrate} examine how organisations can demonstrate trustworthy AI use in public services. These contributions address design research, decision-making, fairness, and trustworthiness. However, they do not centre public value as the organising objective for the design and governance of AI-based systems in public-sector organisations, nor examine how design and governance decisions may affect public-value outcomes. 

Prior published reports from two participatory workshops with UK local authorities and their digital service providers provide further practical motivation~\citep{bastidas2024digitalisation,bastidas2025responsible}. The workshops identified five groups of concern: governance and accountability; transparency and explainability; privacy and security; bias and fairness; and social and human impact. Participants highlighted the lack of clear procedures and accountability frameworks to support decision-making informed by AI-based systems. Transparency concerns included how data are used, shared, and stored, and whether the public understands or consents to these practices. Participants also raised risks concerning sensitive data, discriminatory uses, vulnerable people, job displacement, exclusion, and loss of human agency. 

Taken together, these concerns indicate that the responsible design of AI-based systems in local government cannot be addressed through technical safeguards or ethical principles alone. It requires an integrated approach that connects technical choices with institutional governance, organisational accountability, ethical deliberation, affected communities, and intended public value. 

\section{Research Design and Methods}
\label{sec:methodology}

This paper addresses the research question through a socio-technical conceptual framework and its application within a qualitative case study~\citep{yin2018case}. The paper develops an earlier research direction on socio-technical AI-based system design for public value~\citep{Bastidas2024} into the \textit{Human-Oriented AI} framework. The case study examines a Large Language Model (LLM)-based tool developed for an English local authority planning service. 

\subsection{Conceptual Framework Development} 

This paper develops the \textit{Human-Oriented AI} conceptual framework, building on earlier research that introduced a socio-technical AI architecture framework for public value~\citep{Bastidas2024}. The original framework proposed four socio-technical layers as the design components of the AI-based system: Governance and Management; Public Value Creation; Ethical and Responsible Innovation; and Digital and Technical. It outlines each layer and leaves open the core components within each layer and the relationships between the layers. 

We extend that research in three steps. First, the Digital and Technical layer was refined into Data, Digital, and Infrastructure. This refinement was informed by relevant literature stressing the architectural significance of data and infrastructure requirements in the design and deployment of AI-based systems~\citep{wirtz2019integrated,cabrera2025machine} and aimed to clarify the conceptual scope of the technical layer. Second, concepts were identified and organised within the four layers to establish their core components, drawing on existing literature. The four layers were embedded in a socio-technical context, which was added as an element of the \textit{Human-Oriented AI} framework. The relationships between the layers were articulated to illustrate how the four layers shape one another within that socio-technical context. Third, Planning and Review questions were developed for each layer. These questions translate the layers and core components into practical considerations for anticipatory decision-making before deployment and for retrospective assessment of existing or piloted systems.

The informing literature was identified using a structured approach~\citep{webster2002analyzing}. The search was organised around the four refined layers of the framework: Governance and Management; Public Value Creation; Ethics and Responsible Innovation; and Data, Digital, and Infrastructure. Relevant literature on each layer was identified through searches in Google Scholar and Semantic Scholar and through backward and forward citation tracing from the articles identified for each layer topic. Sources were included when they contributed concepts needed to specify the core components of a layer or the relationships among the layers. Sources were excluded when they addressed AI ethics or public value only at a high level without implications for organisational design or technical architecture. The selected literature was synthesised using a concept-centric approach~\citep{webster2002analyzing}. Concepts were grouped by layer, refined into core components, and then translated into Planning and Review questions for each layer. Table~\ref{tab:components} in Section~\ref{sec:HumanOrientedAIFramework} presents that synthesis.

\begin{figure*}[t!]
\centering
\includegraphics[width=\textwidth]{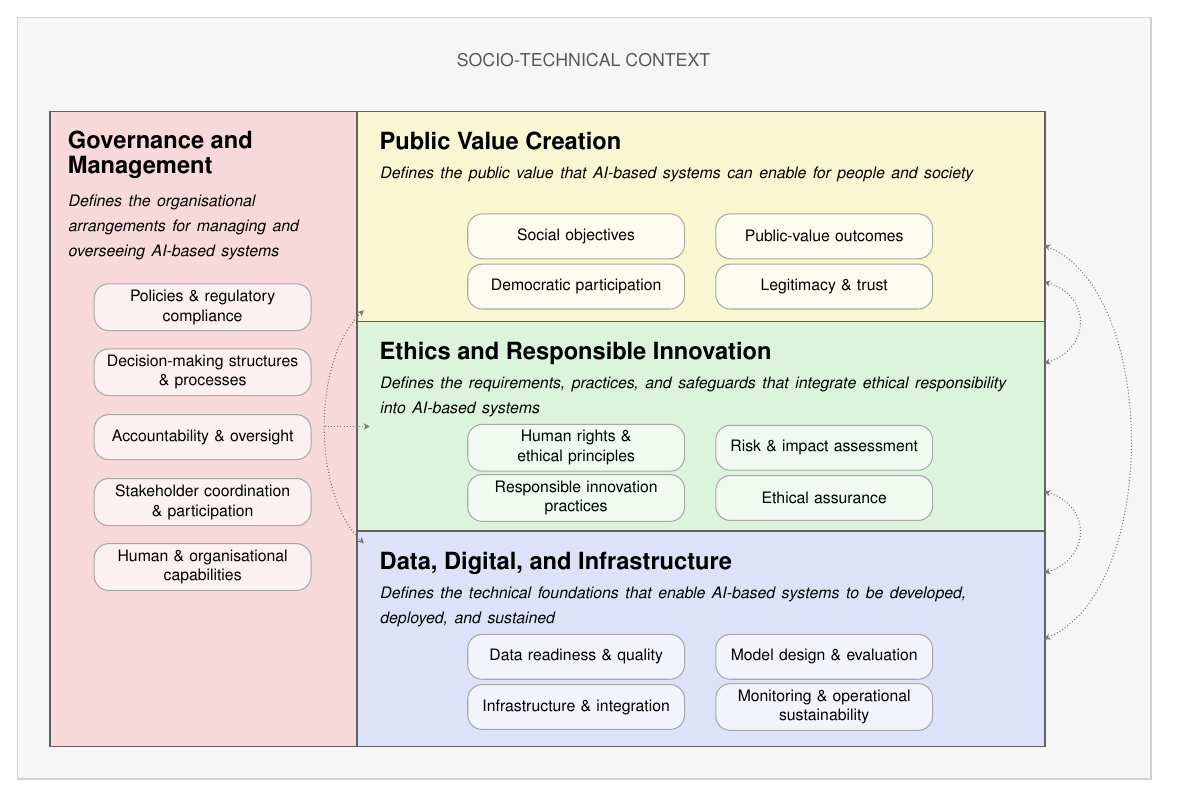}
\caption{\textit{Human-Oriented AI} framework. The framework orients AI-based systems development and deployment toward human, organisational, and societal needs. It outlines four interdependent layers and core components embedded in a socio-technical context. The dotted lines indicate relationships between the socio-technical layers.}
\label{fig:st_framework_layers}
\end{figure*}

\subsection{Illustration through a Qualitative Case Study}

The \textit{Human-Oriented AI} framework is illustrated using a qualitative case study~\citep{yin2018case} of an LLM-based tool developed for an English local authority planning service. The tool summarises public consultation responses and (at the time of data collection) was tested across three live planning consultations. The case was selected because the tool had already been designed and piloted, which allowed us to analyse its design and deployment through the lens of the framework. It was also selected because the project applied generative AI in urban planning consultation, a sensitive setting in which the tool was used to understand public opinion. The case examined how technical design, organisational governance, ethical considerations, and intended public value interact in practice.

\subsubsection{Data Collection and Data Analysis}

The case study relied on two main data sources: semi-structured interviews and publicly available documents, using a direct method and independent analysis~\citep{runeson2009guidelines}. The interviews were conducted with five informants directly involved in the case study, including two project sponsors, two people involved in the development of the tool, and one urban planner officer. The questions covered the roles and ownership of the tool development, how the tool summarised consultation responses, the technical implementation of the tool, the ethical considerations, the public and stakeholder input to the development of the tool, and intentions for its future use. The interviews lasted between 56 and 101 minutes. 

The publicly available documents complemented the interviews. These documents included the public and stakeholder consultation report of the project and the technical FAQs and methodology documentation produced by the development team. The consultation report presents two focus groups with members of the public, urban planners, and practitioners. The technical documentation covers the model, validation, citation tracing, and the comparison of AI summaries with planner outputs. Citizens were not interviewed in this study. Their perspectives were drawn from the consultation report and from the interviews.

Data analysis involved an analytical protocol that mapped the four layers, core components, and Review questions of the \textit{Human-Oriented AI} framework following a deductive approach~\citep{gronmo2023social}. Interview evidence was triangulated with the consultation report and technical documentation. This evidence was analysed through detailed readings and interpretations of the data, using the Review questions for each layer, and synthesised to identify relationships and gaps across the case. Where informants diverged, those differences were retained in the layer analysis. The findings were consolidated into the assessment of each layer presented in Section~\ref{subsec-case-study-analysis}. This process identified where the project aligned with or diverged from the framework and supported the development of implications for practice.

\section{\textit{Human-Oriented AI}: A Socio-technical Framework for Public Value}
\label{sec:HumanOrientedAIFramework}

\begin{table*}[t!]
\centering
\caption{\textit{Human-Oriented AI}: layers, core components, planning questions, and review questions.}
\label{tab:components}
\small
\begin{tabularx}{\textwidth}{%
  >{\raggedright\arraybackslash}p{3.5cm}
  >{\raggedright\arraybackslash}p{4.2cm}
  X
  X}
\toprule
\textbf{Layers (informing literature)} & \textbf{Core components} & \textbf{Planning questions} & \textbf{Review questions} \\
\midrule
\textbf{Governance and Management (cross-cutting layer)}\newline
\textit{Defines the organisational arrangements for managing and overseeing AI-based systems.} 
\newline
\newline
\textit{\citep{fatima2022public,wirtz2020dark,sigfrids2023human,sattlegger2024beyond} }&
\begin{itemize}[leftmargin=1.1em,itemsep=1pt,parsep=0pt,topsep=0pt,partopsep=0pt]
\item Policies \& regulatory compliance
\item Decision-making structures \& processes
\item Accountability \& oversight
\item Stakeholder coordination \& participation
\item Human \& organisational capabilities

\end{itemize} &
Who holds decision-making authority and responsibility, and how will oversight be organised? What organisational structures, policies, and capabilities are required to manage the system throughout its lifecycle? How will accountability and coordination among relevant stakeholders be ensured? &
Are responsibilities, policies and regulatory compliance, accountability arrangements, and oversight mechanisms clearly defined and effective? Is coordination among sponsors, developers, and frontline staff functioning in practice? Does the organisation have the capabilities and resources to oversee the system and respond to emerging issues?
\\
\addlinespace
\addlinespace
\textbf{Public Value Creation}\newline
\textit{Defines the public value that AI-based systems can enable for people and society.}
\newline
\newline
\textit{\citep{moore1997creating,moore2013recognizing,o2007new,Bryson2014,panagiotopoulos2019public,fatima2022public}}
&
\begin{itemize}[leftmargin=1.1em,itemsep=1pt,parsep=0pt,topsep=0pt,partopsep=0pt]
\item Social objectives
\item Public-value outcomes
\item Democratic participation
\item Legitimacy \& trust
\end{itemize} &
What public problem is the system intended to address, and why is AI appropriate? What public value should it create, for whom, and how will intended outcomes be defined? How will citizens and affected stakeholders participate in shaping its objectives? &
Does the system address the intended public problem and deliver the anticipated public value? Are benefits and burdens distributed fairly across affected groups? How do citizens, service users, and frontline staff perceive its legitimacy and trustworthiness? \\
\addlinespace
\textbf{Ethics and Responsible Innovation}\newline
\textit{Defines the requirements, practices, and safeguards that integrate ethical responsibility into AI-based systems.}
\newline
\newline
\textit{\citep{stilgoe2013responsible,von2013vision,borning2013value,leslie2019understanding,koseki2022ai,burr2023ethical}}
&
\begin{itemize}[leftmargin=1.1em,itemsep=1pt,parsep=0pt,topsep=0pt,partopsep=0pt]
\item Human rights \& ethical principles
\item Risk \& impact assessment
\item Responsible innovation practices
\item Ethical assurance
\end{itemize} &
Which human rights, ethical principles, and societal values should guide design and deployment? What risks, harms, and impacts could arise, and how will they be mitigated? What safeguards and opportunities for questioning or challenging decisions should be established? &
Are human rights and ethical principles reflected in design and operation? Are risks and impacts adequately assessed and mitigated in practice? Can affected people understand, question, and challenge system outputs or decisions?\\
\addlinespace
\textbf{Data, Digital, and Infrastructure}\newline
\textit{Defines the technical foundations that enable AI-based systems to be developed, deployed, and sustained.} 
\newline
\newline
\textit{\citep{wang1996beyond,cabrera2025machine,lavin2022technology,wirtz2019integrated}}
&
\begin{itemize}[leftmargin=1.1em,itemsep=1pt,parsep=0pt,topsep=0pt,partopsep=0pt]
\item Data readiness \& quality
\item Model design \& evaluation
\item Infrastructure \& integration
\item Monitoring \& operational sustainability
\end{itemize} &
Are the required data available, representative, and fit for purpose? How will the model be designed and evaluated against relevant performance and fairness criteria? What infrastructure, integration, monitoring, and maintenance arrangements are required? &
Are data quality and representativeness maintained in operational use? Does the model perform reliably against defined evaluation criteria? Are infrastructure integration, monitoring, maintenance, and security arrangements effective?
\\
\addlinespace
\bottomrule
\end{tabularx}
\end{table*}

This section presents~\textit{Human-Oriented AI} as a socio-technical framework for the responsible design and governance of AI-based systems in the public sector. The framework integrates institutional governance, public value creation, ethical responsibility, and technical architectures to orient AI-based systems towards human, organisational, and societal needs. It comprises four interdependent socio-technical layers embedded in a socio-technical context: Governance and Management; Public Value Creation; Ethics and Responsible Innovation; and Data, Digital, and Infrastructure. Figure~\ref{fig:st_framework_layers} depicts the layers that encompass interconnected areas of concern with a set of core components that collectively inform the responsible design and governance of AI-based systems. Governance and Management constitutes a cross-cutting layer that provides the organisational and institutional arrangements for coordinating and overseeing the other three layers. 

The relationships among these layers are bidirectional and iterative. Decisions and developments within one layer generate requirements for, and create opportunities or constraints within, the others. For example, technical capabilities and limitations may influence the feasibility of public value objectives and the nature of ethical safeguards, while ethical requirements and public value considerations may, in turn, necessitate changes to technical architectures and governance arrangements. Governance and Management provides the institutional mechanisms for coordinating these interactions and ensuring that they remain aligned with organisational responsibilities and broader societal expectations. Together, the layers constitute an integrated socio-technical framework in which responsible AI-based system design and governance emerge through their continuous interaction within a specific socio-technical context.

\textit{Human-Oriented AI} serves two complementary purposes: planning and review. As a planning framework, it helps city managers, sponsors, designers, developers, and other stakeholders structure decisions before an AI-based system is developed or deployed, ensuring that relevant organisational, public value, ethical, and technical considerations are addressed. As a review framework, it provides an analytical lens for examining existing or piloted systems, assessing how well their design, implementation, and operation align with the objectives and requirements across the four layers. Table~\ref{tab:components} summarises the four layers, their definitions and core components, and a set of guiding questions for planning and review. These questions translate the conceptual layers into practical considerations that support both anticipatory decision-making and retrospective assessment.

\subsection{Governance and Management Layer}

Governance and Management defines the organisational arrangements for managing and overseeing AI-based systems. These arrangements include policies, decision structures, accountability mechanisms, stakeholder coordination, and capabilities through which AI-based systems are designed, deployed, steered, and sustained~\citep{fatima2022public,wirtz2020dark}. This layer coordinates and oversees public value objectives, ethical requirements, and technical decisions.

The core components cover five areas. Policies and regulatory compliance set the rules within which the system must operate~\citep{fatima2022public,wirtz2020dark}. Decision-making structures and processes clarify who holds authority over design, deployment, and escalation when outputs are contested or fail~\citep{wirtz2020dark}. Accountability and oversight establish responsibility when AI-based systems are used, including when errors or harms occur~\citep{sattlegger2024beyond}. Stakeholder coordination and participation determine which groups are involved across the lifecycle and how their input shapes decisions~\citep{sigfrids2023human}. Human and organisational capabilities cover the competencies, roles, and resources needed to govern the system in practice~\citep{fatima2022public,sigfrids2023human}. These components are interdependent with the other layers. Governance translates public value aims into organisational priorities, sets the conditions for ethical safeguards, and determines whether technical designs can be overseen and sustained in operational use. Weak governance can limit what the other layers can help achieve, even when technical or ethical safeguards are present.

The Planning and Review questions operationalise this layer as presented in Table~\ref{tab:components}. The Planning questions focus on identifying decision-making authority, establishing oversight arrangements, determining required capabilities, and defining how responsibilities and stakeholder coordination will be organised. The Review questions examine whether these arrangements are formalised, functioning effectively, and equipped to support ongoing oversight and accountability.

\subsection{Public Value Creation Layer}

Public Value Creation defines the public value that AI-based systems can enable for people and society. It specifies the social objectives and intended outcomes that justify the use of AI, and the conditions of democratic participation, legitimacy, and trust under which that value can be created and recognised~\citep{moore1997creating,moore2013recognizing,o2007new}. In this sense, public value is a constitutive layer of socio-technical design: creating public value also depends on making it explicit and recognisable within the wider system~\citep{moore2013recognizing,panagiotopoulos2019public,fatima2022public}.

The core components cover four areas. Social objectives define the public problem and purpose the system is intended to serve~\citep{moore1997creating,fatima2022public}. Public-value outcomes specify what benefits should be produced, for whom, and how those outcomes will be recognised~\citep{moore2013recognizing,panagiotopoulos2019public}. Democratic participation concerns how citizens and affected stakeholders shape objectives and remain involved in the system’s use~\citep{Bryson2014,panagiotopoulos2019public}. Legitimacy and trust concern whether the system is accepted as appropriate and trustworthy by citizens, service users, and city managers~\citep{o2007new,Bryson2014}. Public Value Creation is interconnected with the other layers. It informs governance priorities and resource allocation, shapes the ethical boundaries within which public value may legitimately be pursued, and establishes the societal objectives against which technical choices and system performance should be developed and assessed.

The Planning questions focus on the problem to be addressed, why the AI-based system is appropriate, what public value should be created and for whom, and how citizens and affected stakeholders will participate in shaping public value objectives and the system itself. The Review questions examine whether the system addresses the intended problem and delivers the intended public value, how benefits and burdens are distributed, and how citizens, service users, and public-sector staff perceive its legitimacy and trustworthiness.

\subsection{Ethics and Responsible Innovation Layer}

Ethics and Responsible Innovation defines the requirements, practices, and safeguards that integrate ethical responsibility into AI-based systems. It addresses how human rights, ethical principles, and societal values are translated into practical considerations throughout system design, development, deployment, and operation. This layer goes beyond articulating high-level ethical principles to examine how ethics and responsible innovation are operationalised in organisational practices and technical decisions throughout the design of AI-based systems~\citep{koseki2022ai}. 

The core components cover four areas. Human rights and ethical principles (e.g. fairness, transparency, privacy, and accountability) provide the normative basis for the design and use of AI-based systems~\citep{koseki2022ai,leslie2019understanding,borning2013value}. Risk and impact assessment examines the potential harms, impacts across affected groups, and value trade-offs associated with the development and use of AI-based systems~\citep{stilgoe2013responsible,sattlegger2024beyond}. Responsible innovation practices keep anticipation, reflection, deliberation, and responsiveness active across the system lifecycle~\citep{stilgoe2013responsible,von2013vision}. Ethical assurance provides structured ways to evidence that ethical goals and safeguards are being met in practice~\citep{burr2023ethical}. These components are interlinked to the other layers. Ethics helps prevent harm and unintended negative consequences to public value and shapes the technical safeguards required in data and model design. It also depends on governance arrangements that make ethical responsibility part of continuous reflection, deliberation, and organisational practices.

The Planning questions identify which human rights, ethical principles, and societal values should guide the design and deployment of AI-based systems. They also examine what risks, harms, and potential impacts could arise, how they will be mitigated, and what safeguards and mechanisms to contest decisions should be established. The Review questions examine whether human rights and ethical principles are reflected in design and operation, whether risks and impacts are adequately assessed and mitigated in practice, and whether affected people can understand, question, and challenge system outputs or decisions.

\subsection{Data, Digital, and Infrastructure Layer}

Data, Digital, and Infrastructure defines the technical foundations that enable AI-based systems to be developed, deployed, and sustained~\citep{cabrera2025machine,wirtz2019integrated}. It covers the data, models, platforms, and infrastructure through which AI capabilities are realised in organisational settings, and it links those technical choices to the higher-level goals set by the other layers.

The core components cover four areas. Data readiness and quality concern whether available data are fit for purpose in terms of accuracy, completeness, consistency, timeliness, representativeness, and related dimensions~\citep{wang1996beyond,cabrera2025machine}. Model design and evaluation concern how models are selected, trained, validated, and assessed against performance and fairness criteria (e.g. accuracy, bias)~\citep{lavin2022technology,cabrera2025machine}. Infrastructure and integration concern how AI components are embedded in platforms, workflows, and existing information systems~\citep{wirtz2019integrated}. Monitoring and operational sustainability concern whether the system can be maintained, secured, and overseen over time~\citep{lavin2022technology}. These components are interdependent with the other layers. Technical choices enable or constrain public value outcomes, determine which ethical safeguards are feasible, and depend on governance arrangements that support integration, monitoring, and sustained organisational use.

The Planning questions operationalise this layer by guiding stakeholders to assess data availability and suitability, define model evaluation requirements, identify infrastructure and integration needs, and establish monitoring and maintenance arrangements. The Review questions examine whether data and models remain fit for purpose, whether performance meets defined criteria, and whether infrastructure integration, monitoring, security, and operational sustainability are effective in practice within the public sector.

\subsection{Using \textit{Human-Oriented AI}: Planning and Review}
\label{sec:using-framework}

All four layers are needed to design and govern AI-based systems for public value. In planning, project sponsors, city managers, system designers, and other relevant stakeholders use the layers, components, and Planning questions in Table~\ref{tab:components} to structure design decisions before an AI-based system is deployed. In review, these public-sector stakeholders use the same structure as an analytical lens to assess alignment, gaps, and cross-layer tensions in existing or piloted systems. Section~\ref{sec:caseStudy} demonstrates the review use by applying the framework to an LLM-based tool for urban planning consultation.


\section{\textit{Human-Oriented AI} in Urban Planning: A Case Study}
\label{sec:caseStudy}

This section illustrates the review use of the \textit{Human-Oriented AI} framework through a case study of an AI-based tool supporting public consultation in urban planning. The case examines how technical design, organisational governance, ethical considerations, and intended public value interact in practice. The section first describes the case and then presents the assessment across the four layers.

\subsection{Case Study Description}

Statutory planning consultations in English local authorities invite public and stakeholder representations on local plans and related proposals. These representations are often lengthy free-text submissions. Reviewing them places a substantial administrative burden on planning officers and can slow the production of consultation summaries used in later decision-making.

In this case, a planning service developed a Large Language Model (LLM)-based tool to support the analysis of public consultation responses. The tool was designed to summarise thousands of pages of stakeholder feedback and reduce the time required for planners to produce consultation summaries. At the time of data collection, the tool had been tested on three live planning consultations and generated summaries within minutes. Planning officers still read every representation and validate the AI-generated summaries. Time savings were achieved by eliminating the need to draft the summaries manually.

The case sits in a specific socio-technical setting. In English planning, officer judgement is built into how the work is done. When a scheme does not fit local-plan policy, officers use planning judgement to decide whether, on balance, its benefits outweigh its harms. That matters for this case because the AI-based tool enters a domain where human judgement is already central.

The project involved project sponsors, a development team, and planning officers as frontline users and evaluators. Early public and stakeholder views were documented in a consultation report, including two focus groups with members of the public, urban planners, and practitioners. Technical documentation produced by the development team described the model approach, validation mechanisms, citation tracing, and comparison of AI-generated summaries with planner outputs.


\begin{table*}[!t]
\centering
\caption{Summary of case study findings mapped to \textit{Human-Oriented AI} layers}
\label{tab:case-study-findings}
\renewcommand{\arraystretch}{1.2}
\begin{tabularx}{\textwidth}{p{3.1cm} p{4.2cm} X}
\hline
\textbf{\textit{Human-Oriented AI} layers} &
\textbf{Core components} &
\textbf{Findings} \\
\hline
Governance and Management &
\begin{itemize}[leftmargin=1.1em,itemsep=1pt,parsep=0pt,topsep=0pt,partopsep=0pt]
\item Policies \& regulatory compliance
\item Decision-making structures \& processes
\item Accountability \& oversight
\item Stakeholder coordination \& participation
\item Human \& organisational capabilities
\end{itemize} &
Decision authority was identifiable but informal. Participants stressed that the AI-based tool should summarise text and not decide, filter material planning issues, or prioritise responses. Sponsor--developer coordination was relatively close, while the sponsor--planner evaluation handoff was thin and time-pressured. Accountability was asserted as human final say in interviews and the FAQs, and demanded in the consultation report, but no organisational AI accountability policy was evidenced. Oversight rested mainly on qualitative professional judgement without predefined evaluation criteria.
\\
\hline
Public Value Creation &
\begin{itemize}[leftmargin=1.1em,itemsep=1pt,parsep=0pt,topsep=0pt,partopsep=0pt]
\item Social objectives
\item Public-value outcomes
\item Democratic participation
\item Legitimacy \& trust
\end{itemize} &
The tool targets an operational burden in public consultation processing. The clearest evidenced aims are time saving and more consistent summaries prepared by planning officers. Intended public value includes more inclusive and democratic processes with legitimacy through transparency and human oversight. Legitimacy and trust are the main concerns among public and stakeholder groups. Low trust in AI was the most common theme in the consultation report, and clear communication with the public on how AI is used in consultation was recommended.
\\
\hline
Ethics and Responsible Innovation &
\begin{itemize}[leftmargin=1.1em,itemsep=1pt,parsep=0pt,topsep=0pt,partopsep=0pt]
\item Human rights \& ethical principles
\item Risk \& impact assessment
\item Responsible innovation practices
\item Ethical assurance
\end{itemize} &
Ethical principles are present in design but did not appear consistently across actors or stages. Ethics entered late for the sponsor, while a planning lead treated it as a tender deciding factor. FAQs document constrained summarisation, removal of personal information, GDPR compliance, and challenge or revision of summaries. Risk work is partial, including hallucination awareness, a second-agent fairness check, bias discussion, and carbon disclosure. Contestability routes exist through summary confirmation, challenge options, focus groups, and FAQs. However, clearer public consent wording and understandable non-specialist ethics guidelines were still needed.
\\
\hline
Data, Digital, and Infrastructure &
\begin{itemize}[leftmargin=1.1em,itemsep=1pt,parsep=0pt,topsep=0pt,partopsep=0pt]
\item Data readiness \& quality
\item Model design \& evaluation
\item Infrastructure \& integration
\item Monitoring \& operational sustainability
\end{itemize} &
Local historical consultation data support pilot development and model training. Model design includes UK Azure hosting, citation tracing, and a second agent to check misleading summaries. Evaluation remained largely qualitative. Evaluation judgements differed. A planning officer was satisfied with only a minority of sampled outputs, while a planning lead later stressed the outputs were close to what officers would have written themselves. The tool remained standalone, with data and outputs shared by email and PDF reports outside the usual consultation system.
\\
\hline
\end{tabularx}
\end{table*}

\subsection{Case Study Analysis} 
\label{subsec-case-study-analysis}

We applied \textit{Human-Oriented AI} as a lens to review the case, using the analytical procedure described in Section~\ref{sec:methodology}. The Review questions for each layer guided the analysis. Table~\ref{tab:case-study-findings} summarises the findings against the core components. The following subsections present the analysis for each layer.

\subsubsection{Governance and Management} 

Decision-making authority was identifiable in practice, but remained largely informal. A project sponsor steered the work day to day. There is no evidence of a written allocation of AI-related responsibilities within the organisation. At the same time, participants drew a clear boundary regarding what the AI-based tool was allowed to do. The sponsor said officers must judge what a summary includes or leaves out, and that the team did not want the tool “to decide what to include and what not to include,” or to filter what counts as a material planning issue. The tool was to summarise the text. A planning officer treated policy consultation summarisation as judgement work that requires reading representations closely and identifying what is relevant for planning. A second planning lead rejected using the tool to mark “good” examples or to prioritise responses, saying that prioritisation must remain an officer decision.

Stakeholder coordination differed by relationship. Between sponsors and developers, project management was relatively close. The same sponsor described a collaborative process, weekly catch-ups, and “really good communication,” while noting limited visibility of the technical side. Members of the development team also reported meeting the authority weekly over an extended period. A planning lead also described giving the developers an outline, remaining open to change, and receiving regular feedback, including work with the supplier of the consultation system. Between sponsors and frontline planners in evaluation, the arrangement was weaker. Planners did take part in comparing officer and AI-generated summaries. However, a planning officer described a high-level email handoff under time pressure from other consultation work, representation numbers that did not align, and feedback to developers channelled through the sponsor.

Accountability was asserted more than formalised. The sponsor stated that summaries “don't have any bearing on any sort of decision making,” and that officers would still return to the original comments. The technical FAQs also state that planning officers make the decisions relating to the reports and that “the final say is always with humans.” Developers emphasised keeping humans in the loop so the system is not making decisions from start to finish. A planning officer said they would not trust the judgement of an AI-based tool enough to publish representations without reading every one first, because the organisation would remain accountable. A planning lead added that wider local-plan use would need more formalised managerial agreement and continued manual reading to reduce criticism and legal risk. Legal and governance teams were consulted on data handling and retention, GDPR, and third-party use, without deep involvement in the project. The consultation report recorded concern that an AI-based system cannot itself be held accountable if erroneous outputs shape decisions, and recommended developing a policy on who is accountable when AI tools are used in planning tasks. An organisational AI accountability policy was not evidenced.

Oversight capacity rested mainly on qualitative professional judgement. The sponsor explained that clear evaluation criteria were difficult to define for summarisation, that “there wasn't a criteria,” and that the keep or use decision followed side-by-side comparison of officer and AI-based tool summaries. Developers described the live comparison as qualitative feedback. The planning officer also characterised assessment as qualitative. A second planning lead described the comparison of manual versus AI-based summaries as subjective, but grounded in the experience of urban planners. 

\subsubsection{Public Value Creation}

The AI-based tool targets an operational burden in processing large volumes of public consultation responses. It aims to reduce the time required to summarise representations and to support consistency in the summaries. A member of the development team described the aim as helping to reduce some of the burden on local governments in generating summaries. A project sponsor put time saved first among expected outcomes and hoped for greater consistency across the summaries prepared by planning officers. A planning lead linked relief from processing large volumes of consultation responses to freeing time for engagement with more people and more diverse groups. The technical FAQs report that, across three live consultations, officers took about 65 hours to process, summarise, and respond to each representation. This time included about 18.5 hours on summarising alone, while the AI-based tool took about 16 minutes to summarise each submission and produce an additional summary report.

The intended public value of the AI-based tool is to enable more inclusive and democratic planning processes.  The sponsor said individual response summaries remain important, but a summary report was developed to allow communities, councillors, and members to have an overview of the main issues by theme. The technical FAQs describe analysis of where submissions came from, including differences by area and level of deprivation. The consultation report notes that public focus groups were concerned about unequal representation across places and social groups. A planning officer stressed that people should feel that they are being listened to and responded to appropriately, and that the tool should not simply surface the loudest voice or strongest narrative. A further intended contribution is legitimacy through transparency and human oversight. The sponsor pointed to FAQ explanations and to keeping an “officer in the loop, human in the loop,” and that “officers will still be looking at the original representations”. 

In the evaluation process, AI-generated summaries were compared with officer summaries, but published outputs still followed the officer versions. A planning officer questioned the processing speed figures and the quality of the AI-based tool outputs: “I know there's a lot of shiny stats and figures to say yeah, 6 minutes, but was the quality good, was the output what we asked for? How could it be improved… I'd like to make sure it's right before I hand it out”. 

Legitimacy and trust are the most relevant public value concerns. The consultation report states that a low level of trust in AI was the most common theme across public and stakeholder groups. It stresses that trustworthy AI-based tools need transparent methods and human checking throughout. It also recommends clear communication to the public and users of the planning system on how AI is being used during consultation stages. The sponsor recognised public worry that consultation representations might not be properly considered if an AI-based tool does all the processing and summarising. The planning officer expected “a lot of backlash” if the public saw AI use as the council “being lazy and relying on AI” when the intended benefit was to simplify the process.

\subsubsection{Ethics and Responsible Innovation} 

Ethical principles are present in the design of the AI-based tool, but ethics did not appear consistently across actors or stages of the project. A project sponsor said AI ethics was not a priority until conversations with researchers in this area. After that, the project team worked with information governance within their organisation on personal data and a data protection impact assessment. A planning lead, by contrast, said ethics mattered from the outset and was a deciding factor in the selection of the tender for the AI-based tool. The technical FAQs state that the tool is constrained to summarising representations, that personal information is removed, that the tool complies with GDPR, and that submitters can challenge or ask for revisions to summaries. A planning officer suggested clearer public transparency and consent about the use of AI on consultation information before wider deployment. The planning lead also called for clearer ethics guidelines, understandable for non-specialists, that distinguish mandatory requirements from recommended practices.

Risk and impact assessment is present but partial. The sponsor recognised the risks related to hallucinations and said the AI-based tool has been trained on local consultation representations and planning terminology. Developers described a second agent that checks the output of the summarising model. As one developer put it, one model produces the summary, then “a separate agent… compares it to what was originally written and says, is this a fair summary?” That agent “return[s] a score between nought and 100,” and if the score falls below a set value, the summary can be regenerated. The consultation report records public and stakeholder concern about bias in training data, ethical implications, and the environmental impacts of AI-based systems. The technical FAQs acknowledge dominant-perspective bias in underlying models and say the tool is limited to summarising what representations say. They also report an approximate carbon impact of about 4.32 grams of CO2 for each document summarised.

Affected people have some routes to question the outputs of the tool. Existing practice includes sending summaries back for respondents to confirm whether they are a true reflection of what they submitted, and the project explored validating summaries at the point of submission. The technical FAQs state that submitters can challenge or request revisions. Focus groups and the publication of the FAQs also gave the public and stakeholders space to raise concerns and receive explanations of how the tool works.

\subsubsection{Data, Digital, and Infrastructure} 

Local data was available to develop the prototype of the AI-based tool. The consultation platform supplier provided representations so the prototype could be developed from about fifteen years of stored local consultation text.  The technical FAQs report that the tool was based on trialling the code on 100,385 representations across 164 documents from 2012 to 2024, together with citation links from summary points back to individual submissions. A planning lead also described training on local historical data as making the tool bespoke to the council, with further training needed for reuse elsewhere. A planning officer still found practical problems regarding data handling in live testing, including mismatched identifiers and the need to prepare PDF attachments for the tool,  adding manual work before summarisation could run.

Model design includes several safeguards. Developers used an OpenAI model hosted through Microsoft Azure in the United Kingdom for data protection reasons, cost, and familiarity. A second agent checks whether summaries fairly reflect original text and returns a score. Citation tracing is documented in the technical FAQs as a way to link reported points to source submissions. Evaluation of reliability, however, remained largely qualitative. A project sponsor said it was “quite difficult to come up with a clear criteria” for summarisation quality, asking how one would “assign a percentage… in terms of accuracy.” They concluded “there wasn't a criteria,” because summarising comments is “not a black and white approach” and can be “a bit subjective.” Instead, officers compared original representations, officer summaries, and AI-generated summaries side by side and judged whether the AI outputs covered the issues raised in enough depth. Developers also described evaluation based on qualitative feedback. The planning officer judged accuracy, wording fidelity, and style and was satisfied with only a minority of outputs in the sample reviewed. The planning lead added that evaluation feedback stressed the need for factual language in the summaries. Time comparisons such as about 65 hours versus about 16 minutes are reported in the technical FAQs, but those figures measure speed more than agreed quality or fairness criteria.

Infrastructure and integration are clear gaps. Cloud hosting and security safeguards are documented in the technical FAQs. Processing uses UK-based servers described as GDPR compliant, and the FAQs state that submission text is not stored by the cloud service. However, data and outputs of the AI-based tool are shared by email, spreadsheet links, and PDF reports rather than through the planners' usual consultation system. The planning lead described the tool as standalone, with data taken out of the consultation platform and fed into the tool, and seamless platform integration as the next step.

\section{Discussion}
\label{sec:discussion}

This section discusses the case findings in relation to the \textit{Human-Oriented AI framework}. The case study provides an opportunity to examine how technical design, organisational governance, ethical considerations, and intended public value interact within the institutional and professional context of urban planning. 

\subsection{Human Oversight and Organisational Accountability}

The case study illustrates how the core components of \textit{Human-Oriented AI} are translated into practice within the institutional and professional context of urban planning. The findings show that human orientation depends on the interaction between technical design, organisational governance, ethical commitments, and public value objectives. Although the AI-based tool was developed to support planning officers, the case reveals challenges in translating this intention into organisational practice.

An important finding concerns the distinction between human involvement and meaningful human oversight. Planning officers retained responsibility for reviewing representations and validating AI-generated summaries. However, the organisational arrangements supporting this responsibility remained relatively informal. The absence of predefined evaluation criteria, formal accountability arrangements, and structured feedback mechanisms raises questions about the conditions required for effective human oversight. This is particularly relevant in urban planning, where professional judgement involves interpreting competing interests and assessing context-specific considerations. The case suggests that meaningful human oversight requires clear responsibilities, appropriate professional capacity, and organisational mechanisms that support the review and contestation of AI-generated outputs.

\subsection{Socio-technical Context and Discretionary Decision-Making}

The automation of existing organisational processes with AI requires reflection on how these processes have been designed and the decisions underpinning them. Organisational processes often depend on the context. Their automation requires an understanding of existing practices, professional responsibilities, and institutional constraints~\citep{newman2025ai}. In the urban planning case, this includes examining how planning officers analyse consultation responses and the ethical and legal considerations associated with this work.

The case illustrates the risks of introducing an AI-based tool into organisational processes that rely on professional judgement and discretionary decision making. Planning officers interpret consultation responses through their knowledge of planning policies, local contexts, and competing interests. Automating aspects of this work can introduce additional uncertainties if the underlying assumptions and decision-making practices have not been adequately examined~\citep{delacroix2025transtional}. The adoption of AI-based systems requires collective reflection on existing processes and the involvement of different stakeholders from the early stages of design. This includes frontline professionals, organisational decision-makers, technical developers, and affected members of the public.

Transferability is also bounded by this socio-technical context. The case sits in English urban planning, where officer judgement is already central, and the planning system is discretionary. A member of the development team noted that local authorities may approach consultation processes differently. This suggests that the AI-based tool should not be assumed to transfer unchanged across different local authority contexts.

\subsection{Public Value and Trust}

The findings also highlight the relationship between operational efficiency and public value. Reducing the administrative burden of processing consultation responses represents a clear organisational benefit. However, the contribution of these efficiency gains to democratic participation remains an intended outcome. The public and stakeholder engagement identified concerns about accuracy, transparency, and the representation of diverse perspectives. These concerns indicate that the legitimacy of AI-supported consultation depends on public confidence that representations are adequately considered and that responsibility for potential errors remains identifiable. Without that trust, efficiency gains risk remaining organisational improvements that do not translate into public value.


\subsection{Ethics and Responsible Innovation by Design}

The case highlights a gap between technical safeguards and the institutionalisation of ethical practices. The AI-based tool incorporated several safeguards, including personal data removal, citation tracing, and an automated verification mechanism to assess the fairness of generated summaries. These measures demonstrate attention to data protection, traceability, and output reliability. However, ethical considerations were not consistently embedded across the project. Interviews revealed different understandings of when ethics became a priority, while the absence of clear organisational guidelines and formal responsibilities limited the institutionalisation of ethical practices. Furthermore, concerns about bias, representational fairness, and environmental impacts require broader assessment and reflection among stakeholders. This suggests that ethics by design requires organisational commitment throughout the AI lifecycle. It also requires clear responsibilities, participatory risk assessment, and mechanisms for involving affected stakeholders in both identifying and addressing potential harms. Good intentions alone are insufficient to ensure that AI-based systems are ethical and responsible in the public sector~\citep{koseki2022ai}. Such systems can produce unintended harms, including the reproduction or reinforcement of existing biases and inequalities. Ethical considerations and responsible innovation should therefore be integrated from the earliest stages of AI-based system design.

\subsection{Interdependence of the \textit{Human-Oriented AI} Framework Layers}

An important insight from the case concerns the interdependence of the four layers of the \textit{Human-Oriented AI} framework. For example, the reliability of AI-generated summaries depends on technical safeguards and evaluation processes, which are shaped by organisational governance and professional oversight. Similarly, the intended public value of more inclusive and democratic planning processes depends on ethical considerations concerning fairness, transparency, and the representation of different perspectives. The case demonstrates that gaps in one layer can affect the outcomes of others. Technical safeguards, for instance, cannot independently establish institutional accountability or public trust. At the same time, for example, removing personal information and allowing submitters to challenge summaries are concrete safeguards. However, these measures do not necessarily resolve questions about whether members of the public know that AI is being used, how they are informed about its role, or what ethical expectations, sharing, understanding, and practices should guide its deployment and daily operation.

Overall, the case demonstrates the use of the \textit{Human-Oriented AI} framework as an analytical approach for reviewing AI-based systems in public-sector contexts. Its application supports the identification of strengths, gaps, and interdependencies across institutional governance, organisational accountability, ethical deliberation, and public value. In particular, these findings point to implications for research on AI-based systems in the public sector: the conditions of meaningful human oversight, the gap between efficiency and public value, and the limits of safeguards without institutionalised governance that guides shared and continued ethical reflection, deliberation, and integration.

\section{Summary of Contributions and Implications}
\label{sec:contribution}

This section summarises the research contributions of this study as well as its practical implications for practitioners.

\subsection{Research Implications}

First, this study contributes to Information Systems research on socio-technical design and governance by developing a conceptual framework that connects AI-based system design decisions, governance mechanisms, ethical responsibility, and public value creation. \textit{Human-Oriented AI} integrates them through four interdependent layers with explicit relationships between them, and through Planning and Review questions that help operationalise alignment across those concerns in public-sector settings. The framework brings Human-Centred AI into dialogue with a socio-technical perspective that foregrounds human needs and public value at the organisational level in the public sector. 

Second, the study demonstrates the review use of \textit{Human-Oriented AI}. It shows how the layers, core components, and Review questions can organise evidence on public-sector AI-based systems and surface cross-layer gaps, including the presence of technical and ethical safeguards alongside weak formal governance. This creates opportunities for further research on applying the Review questions across multiple public-sector AI cases, and on testing the framework’s planning use before deployment.

Third, the case highlights how the complexity of socio-technical AI-based systems becomes a design concern. The case examines a Large Language Model (LLM)-based tool developed for an English local authority planning service. LLMs rely on probabilistic models that make system components non-deterministic, data-driven, and prone to hallucinations~\citep{d2024large, cabrera2025systems}. These properties affect system alignment and reliability. Existing research often frames these issues as technical flaws to be mitigated. This study reframes them as socio-technical architectural challenges that must be addressed in the design of governance structures, accountability mechanisms, and technical safeguards. This opens new research avenues on how architectures can mediate the balance between automation, accountability, and trust from a socio-technical perspective.

\subsection{Implications for Practice}

First, the case study shows that ethical coherence cannot be achieved through abstract principles alone~\citep{mittelstadt2019principles}. The project went beyond principles by conducting focus groups with the public and stakeholders, and by publishing FAQs that documented methodology and ethical considerations. It also implemented safeguards such as personal data removal, GDPR compliance, and an agent check on summary fairness, and emphasised human oversight and submitters’ right to challenge summaries. Ethical coherence nonetheless remained incomplete without formal accountability structures and systematic oversight. AI-based systems are not neutral tools. They are socio-technical systems embedded in processes, structures, capabilities, and cultures. In practice, the governance of AI-based systems needs to be institutionalised early, with decision rights, escalation paths, and documentation practices built into consultation stages. Without this, trust and legitimacy continue to depend on ad hoc arrangements and the goodwill of individual project teams.

Second, the case study shows that efficiency alone, such as rapid summarisation of public consultation responses, is insufficient~\citep{pasmore2019reflections}. Although the tool promised efficiency, scepticism from planners and citizens showed that trust and legitimacy matter as much as speed. Leaders therefore need mechanisms that communicate how AI is used, clarify accountability when errors occur, and support stakeholder participation and communication across the AI-based tool lifecycle. Otherwise, efficiency gains risk coming at the expense of democratic legitimacy.

Third, the case study points to the importance of ethical innovation capacity~\citep{ernst2025ethical}. The rapid prototyping of the tool demonstrated agility, but also created dependency on external development capacity and left gaps in integration with local systems. For practice, leaders need to treat innovation as capability building. Technical experimentation and pilots are not enough on their own. Training planners in socio-technical AI-based systems and AI ethics, embedding public engagement competencies, and aligning procurement with governance requirements are essential for sustaining innovation and mitigating risks.

\section{Conclusion, Limitations and Future Research}
\label{sec:conclusion}

This paper developed the \textit{Human-Oriented AI} framework that connects AI-based system design with organisational governance, ethical responsibility, and public value. It builds on earlier research that introduced a socio-technical AI architecture framework for public value~\citep{Bastidas2024}. The framework integrates four socio-technical layers, their definitions and core components, and a set of guiding questions for Planning and Review. These questions translate the conceptual layers into practical considerations to support both anticipatory decision-making and retrospective assessment.

The Review use of the framework was illustrated through a qualitative case study of an LLM-based tool developed for an English local authority planning service. The case analysis suggests that even when technical and ethical safeguards are present, public value creation and professional trust remain fragile without formalised accountability policies, sponsor and planner coordination, and workflow integration. In this study, \textit{Human-Oriented AI} served as a conceptual lens to examine how to design AI-based systems for public value. The results indicate the need for adaptive governance, particularly in areas of ecosystem coordination, public engagement, AI ethics, and co-design. \textit{Human-Oriented AI} offers practitioners an integrated approach to assess alignment across layers, identify governance gaps, and trace how design decisions support or undermine intended public value outcomes.

The choice of a single case study allowed for an in-depth and rich understanding of the socio-technical dynamics surrounding AI adoption. However, as a trade-off, the findings cannot claim full generalisability across different organisational contexts, AI technologies, or national regulatory environments. For example, the study focused on a generative summarisation case within the UK planning sector, operating under a specific legislative and organisational context. The analysis applied the framework in its review use. The informant group was small (five interviews across sponsors, developers, and planners). Citizen and submitter views were triangulated from project documents rather than from direct interviews. 

Future research could extend \textit{Human-Oriented AI} by examining multiple cases across diverse institutional and regulatory settings, investigating Planning use before deployment and how contextual factors influence governance configurations, risk mitigation strategies, and value outcomes. Additionally, the case study findings reflect a snapshot of the project at the time of data collection. We did not assess whether processes or outcomes changed in later stages of the pilot or in subsequent consultations. Such questions would require future research.

\bibliographystyle{bise} 
\bibliography{ref} 
\end{document}